\pdfoutput=1
\documentclass[11pt]{article}
\PassOptionsToPackage{table}{xcolor}
\usepackage[final]{acl}

\usepackage{times}
\usepackage{latexsym}
\usepackage[T1]{fontenc}
\usepackage[utf8]{inputenc}
\usepackage{microtype}
\usepackage{inconsolata}
\usepackage{graphicx}
\usepackage{booktabs}
\usepackage{xcolor}
\usepackage{xspace}
\usepackage{enumitem}
\usepackage{fancyvrb}
\definecolor{statecolor}{HTML}{B8408F}

\definecolor{commentcolor}{HTML}{868E96}
\definecolor{defaultrow}{HTML}{EEF1F4}

\newcommand{\figcode}{\fontsize{5.1}{5.95}\selectfont}
\definecolor{cellbg}{HTML}{F7F8FA}
\definecolor{cellframe}{HTML}{D5DAE0}
\newcommand{\designcell}[4]{\fcolorbox{cellframe}{cellbg}{\parbox[t][#1][t]{0.465\linewidth}{%
  {\fontsize{6}{7}\selectfont\textbf{#2}\hfill #3}\\[1.5pt]\BUseVerbatim[fontsize=\figcode]{#4}}}}

\newcommand{\mcpweb}{MCP-Web\xspace}

\title{MCP-Web: Effortlessly Exposing\\Frontend State, Actions, and UIs as Tools to AI Agents at Scale}

\author{Fritz Lekschas \\
  Ridge AI \\
  \texttt{fritz@ridgedata.ai} \And
  Emily Reif \\
  University of Washington \\
  \texttt{emreif@cs.washington.edu}}

\expandafter\def\expandafter\UrlBreaks\expandafter{\UrlBreaks\do\-}

\begin{document}
\maketitle

\begin{abstract}
AI agents that operate web apps can increase accessibility and productivity,
but users should be able to take over at any point. Such
\emph{human--AI parity} is hard to achieve when agents act through a different
path than the user, such as a backend MCP server. We argue that designing a
web app around declarative reactive state makes parity straightforward: every
state only needs to be reachable by the user through the GUI and by the agent
through tools generated from the state's schema. For large schemas, the tools
are the hard part: strict tool calling rejects them, and it remains unclear
which alternative works best. We present \mcpweb, a set of open-source libraries
that expose a web app's state, actions, and UI as Model Context Protocol (MCP)
tools even when the state is large. To find a scalable design, we compared JSON and code
interfaces, with one tool for the whole schema or many small tools, on three
visualization grammars with schemas of 42k to 385k tokens, using six model settings
over 4,320 generations. With full documentation, one JSON or code tool reached similar quality, but many small tools averaged 9--19$\times$ more tokens than one
program calling them. Hence, \mcpweb defaults to JSON tools and offers a code tool
with a schema index for large schemas.
\end{abstract}

\section{Introduction}
\label{sec:intro}

\begin{figure*}[t]
  \centering
  \includegraphics[width=0.9\textwidth]{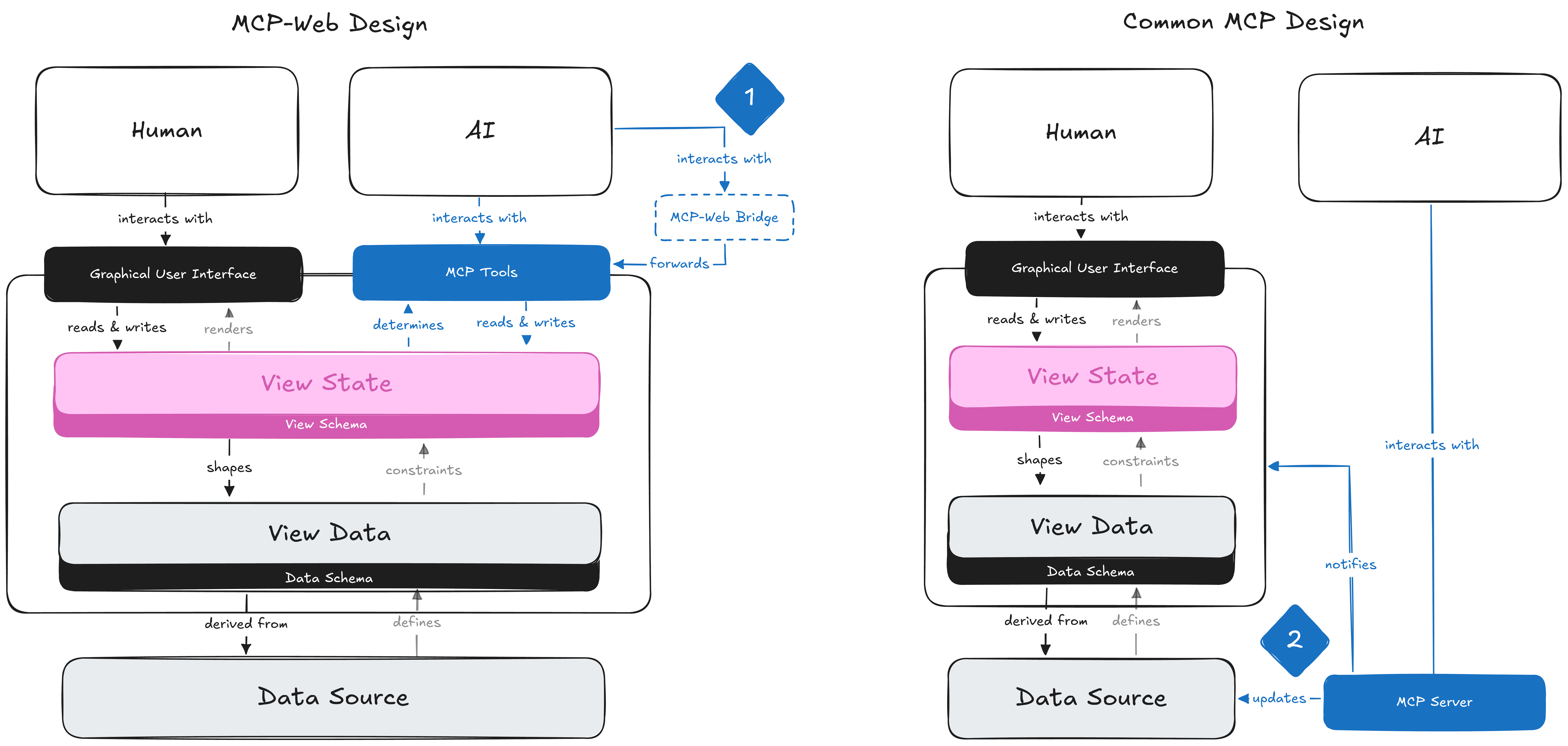}
  \caption{Two designs for making a web app controllable by AI. Blue marks
    the AI's path through MCP. In \mcpweb (left), the view schema determines
    the MCP tools, and the AI reads and writes the same view state that the
    user changes through the GUI, so parity needs to be ensured only in this
    layer. Agents outside the browser use a bridge (1) that only forwards
    calls. In a common MCP design (right), the AI acts
    through an MCP server that updates the data source, and the user's view
    changes only once the server notifies the client (2). Parity has to be
    engineered for every action, and view state that the data source does not
    hold has to be duplicated in the server.}
  \label{fig:architecture}
\end{figure*}

End-user software has long been built for people interacting through
screens and mice. Unlike command-line tools and APIs, graphical user
interfaces (GUIs) were rarely built with programmability in mind, making them hard to
automate. With large language model (LLM) agents, there
is little reason not to make them fully programmable for improved accessibility and
productivity.

However, neither asking an agent nor operating the GUI directly is best for every
task. For instance, comparing two groups is faster to request in natural language
(e.g., ``compare A against B''), while adjusting a camera position is faster
with a mouse. Hence, an ideal interface supports
mixed-initiative interaction~\citep{horvitz1999mixed} with \emph{human--AI
parity}, i.e., whatever the user can do, the AI can do and vice
versa. This lets the user choose how much to automate without losing
control.

Existing approaches let AI agents act on web apps along a different path than the user. GUI and web agents operate the rendered interface through screenshots or the DOM~\citep{zhou2024webarena}, API-first agents call the app's backend directly~\citep{lu2025axis}, and emerging protocols such as WebMCP and AG-UI let a web page register tools or synchronize its state with an agent. Hence, gaps in what either party can control arise easily, and parity has to be engineered for every app.

Here we present \mcpweb, a set of open-source libraries for making web apps
controllable by humans and AI alike. Instead of giving the agent its own path
to the app, \mcpweb makes the frontend the main \emph{control gateway}: both
the user and the agent operate on the same \emph{declarative app state}. The
user changes it through the GUI, and the agent changes it through MCP tools
that are generated from the state's schema (Figure~\ref{fig:architecture}). This is useful when the frontend holds rich \emph{view
state}, which describes how the user looks at the data rather than the data
itself and is typically not persisted in the backend. Every interactive app
has some view state, since each interaction must be represented. In a flight
search, for instance, the dates, filters, and fares under comparison only
exist in the app until the user books. In data apps, the same data can be
filtered and aggregated in many ways, and each data view can be shown in
many visual forms, which leads to a huge space of view states.

For parity, both parties must be able to reach this entire space. However,
for an agent, generating instances of large and complex schemas remains
challenging. For
instance, the schema of the visualization grammar
Vega-Lite~\citep{satyanarayan2017vegalite} has hundreds of definitions with
deep recursion, and providers reject such schemas in strict
mode~\citep{geng2025jsonschemabench}. Short of
training a model for such schemas, there are two strategies:
breaking the schema into small tools or letting the model write a
program that builds the state~\citep{wang2024codeact, varda2025codemode}. Both are in use, but which one is more accurate or efficient for a single
large state schema remains unclear.

To find out, we compared both strategies, along
with other interface choices, on three large visualization grammars,
Vega-Lite, Gosling~\citep{lyi2022gosling}, and
GenomeSpy~\citep{lavikka2024genomespy}, using six model settings. We chose
visualization grammars because their schemas are used in the real world, large, and
complex, and their output renders to an image that is easy to compare against
a reference. With full documentation, many small tools averaged 9--19$\times$ more tokens
than one program calling them, as they need more turns that
each resend all tool definitions. With one tool, JSON and code performed alike.

These findings informed \mcpweb's tool design, which
offers efficient JSON and code tools for controlling declarative state.
\mcpweb is implemented in TypeScript and works with any JavaScript framework,
state management library, and MCP client. Its code is available at
\href{https://github.com/flekschas/mcp-web}{\nolinkurl{github.com/flekschas/mcp-web}}, and the docs and six live
demos at \href{https://mcp-web.dev}{\nolinkurl{mcp-web.dev}}.

\section{System Design}
\label{sec:system}

\subsection{Design Philosophy}
\label{sec:philosophy}

The key design decision behind \mcpweb is to make the frontend the main
control gateway (Figure~\ref{fig:architecture}). As both parties change the
same state, parity only requires that every piece of state is reachable
through both the GUI and a tool.

This matters when the space of view states is larger than the
source data model, as in most interactive data apps. Notifying the
frontend about backend changes can work too, but adds a second control
layer that must be kept in sync with the frontend. However, the common
MCP design fits better when the frontend is a thin view over backend
resources, when the agent needs tools that no user sees, or when users
want to delegate tasks without opening the app, which \mcpweb requires
since its tools run in the frontend.

\subsection{Architecture}
\label{sec:architecture}

Compared to the common MCP design, \mcpweb inverts the control flow: the web
app registers and executes the tools, and the bridge only relays tool calls to
it, so the web app effectively becomes the MCP server.
\mcpweb consists of three core packages.
\texttt{@mcp-web/core} runs in the web app, where it registers tools and
executes their handlers. \texttt{@mcp-web/bridge} acts as both an MCP server
and a WebSocket server that exposes the tools of all connected web apps and
forwards each tool call to the web app that registered it. The bridge runs in
Node, Bun, and Cloudflare Workers. AI agents connect to the bridge via remote MCP or, for local MCP hosts,
via our stdio wrapper \texttt{@mcp-web/client}. Since every browser
tab is its own session, an agent can control several instances of a web app
at once.

Since the web app, rather than the bridge, defines the tools, the same tools are
also registered with WebMCP~\citep{webmcp} when the browser supports it
(no bridge needed), and as app tools~\citep{mcpapptools} when the
\texttt{mcpApp} option opens the entire web app as an MCP App~\citep{mcpapps}
inside the chat. In all three cases, the agent calls the tools generated from
the state.

\subsection{From State to Tools}
\label{sec:tools}

Most of the work to make a web app AI-controllable has nothing to do with AI
and everything to do with structuring the frontend state well.
As shown in Figure~\ref{fig:code}, to turn state into MCP tools, developers describe each piece of state with a
Zod schema, which \texttt{addStateTools()} turns into a getter and a setter
tool. The schema's descriptions become the tools'
documentation~\citep{hsieh2023tooldoc}, and every
tool call is validated by the same handler as a change through the GUI.
Following the principles of declarative reactive state, persistent settings
are modeled as declarative state and anything that can be derived as derived
state, so the tools cover exactly what the user can change. However, not
everything fits declarative state well. Transient or rule-bound operations, such as deleting all todos or a move in checkers, are easier modeled as bespoke tools with \texttt{addTool()}.
See \href{https://mcp-web.dev/demos/todo}{\nolinkurl{mcp-web.dev/demos/todo}} for a todo app demo.

\subsection{Tools for Large State Schemas}
\label{sec:codetool}

A single getter/setter tool works well for small state schemas but faces two problems
with large ones. First, strict tool calling can reject large schemas.
Hence, \mcpweb does not rely on strict mode but validates every call against the tool's
schema and returns the errors.
Second, every change requires sending back the entire state, even to change one value.
\mcpweb offers two alternatives. With the \texttt{expand} option, it splits a large schema at its arrays and records and exposes each part as tools for partial updates (\emph{expanded tools}). With the \texttt{codeMode} option, it adds a
\emph{code tool} that lets the agent change the state with a program.

\begin{figure}[t]
\begin{Verbatim}[fontsize=\fontsize{7.5}{8.7}\selectfont,frame=single,framesep=1.5mm,numbers=left,numbersep=2pt,xleftmargin=8pt,commandchars=|\[\]]
|commentcode[// Declarative todo app state]
|statecode[const Todos = z.array(z.object({]
|statecode[  title: z.string().describe('The task'),]
|statecode[  done: z.boolean().default(false),]
|statecode[}));]

|commentcode[// Connects the app to the bridge]
const mcp = new MCPWeb({
  name: 'Todo', description: 'A todo app',
});

|commentcode[// Adds get_todos and code_todos]
mcp.addStateTools({
  name: 'todos', description: 'All todos',
  schema: Todos,
  get: () => store.todos,
  set: (todos) => { store.todos = todos; },
  codeMode: createCodeMode(),
});

|commentcode[// Transient operation as custom tool]
mcp.addTool({
  name: 'clear_done',
  description: 'Delete all completed todos',
  handler: () => clearDone(store),
});

|commentcode[// Shows <Statistics /> as an app in the chat]
mcp.addApp(createApp({
  name: 'show_statistics',
  description: 'Show todo statistics',
  component: Statistics,
  handler: () => getStatistics(store),
}));
\end{Verbatim}
  \caption{A minimal \mcpweb todo app setup. Even as the state's schema (\textcolor{statecolor}{pink}) grows, the code that registers its tools stays more or less the same.}
  \label{fig:code}
\end{figure}

The code tool has two main benefits. First, a program can read, change, and
write back the state, so the state never has to pass through the model.
Second, a program can batch several operations into a single turn. Programs
run in a sandboxed iframe and reach the web app only through the given
functions, which go through the same handlers and validation as direct tool
calls. The code tool is enabled with a single line (line~18
in Figure~\ref{fig:code}). We did not make the code tool the default, as it adds about
9\,kB (gzipped) to the app up front, and our evaluation shows that it pays
off mainly when a large state is split into many tools
(\S\ref{sec:consequences}).

Our evaluation also informed three other features for large schemas.
First, the \texttt{schemaIndex} option replaces
the full schema in the tool description with a compact index of every property
name and as many types as fit, for both the JSON setter and the code tool. Second, the code
tool reports the errors of all invalid calls of a program at once. Third, developers can add hints for known
failure patterns, as error messages that name the next step
help agents recover~\citep{xu2026mcperrors}.

\begin{SaveVerbatim}[commandchars=|\[\]]{ifJsonSpec}
|commentcode[// turn 1]
submit({spec: {
  mark: {type: "bar", tooltip: true},
  encoding: {
    x: {field: "Category", ...},
    y: {field: "Value", ...},
    color: {field: "Segment", ...}
  }
}})
\end{SaveVerbatim}
\begin{SaveVerbatim}[commandchars=|\[\]]{ifJsonCtor}
|commentcode[// turn 1: five calls]
create_mark_def({type: "bar"})
create_position_def({value:
  {field: "Category", ...}})
create_color_def({value:
  {field: "Segment", ...}})
...
|commentcode[// turn 2]
create_spec({value: {mark: ...,
  encoding: {x: ..., y: ...}}})
|commentcode[// turn 3]
submit({spec: ...})
\end{SaveVerbatim}
\begin{SaveVerbatim}[commandchars=|\[\]]{ifCodeSpec}
|commentcode[// turn 1]
code(`return {
  mark: {type: "bar", tooltip: true},
  encoding: {
    x: {field: "Category", ...},
    y: {field: "Value", ...},
    color: {field: "Segment", ...}
  }
};`)
\end{SaveVerbatim}
\begin{SaveVerbatim}[commandchars=|\[\]]{ifCodeCtor}
|commentcode[// turn 1: one program, seven calls]
code(`
const mark = await create_mark_def(
  {type: "bar"});
const x = await create_encoding_part3(
  {x: {field: "Category", ...}});
const c = await create_encoding(
  {color: {field: "Segment", ...}});
...
return create_spec({value: {mark,
  encoding: {...x, ...y, ...c}}});`)
\end{SaveVerbatim}

\begin{figure*}[t]
  \centering
  \begin{minipage}[b]{0.515\textwidth}
    \setlength{\fboxsep}{2.5pt}%
    \designcell{63pt}{JSON, whole spec}{1 turn, 120k tokens}{ifJsonSpec}\hfill
    \designcell{63pt}{Code, whole spec}{1 turn, 120k tokens}{ifCodeSpec}\\[4pt]
    \designcell{81pt}{JSON, constructors}{3 turns, 1.1M tokens}{ifJsonCtor}\hfill
    \designcell{81pt}{Code, constructors}{1 turn, 137k tokens}{ifCodeCtor}\\[3pt]
    {\fontsize{6}{7}\selectfont Each also ran with a schema index instead
    of full docs; whole spec with an index also with error hints. Turns
    exclude the final reply.\par}
  \end{minipage}\hfill
  \begin{minipage}[b]{0.475\textwidth}
    \centering\includegraphics[height=175.7pt]{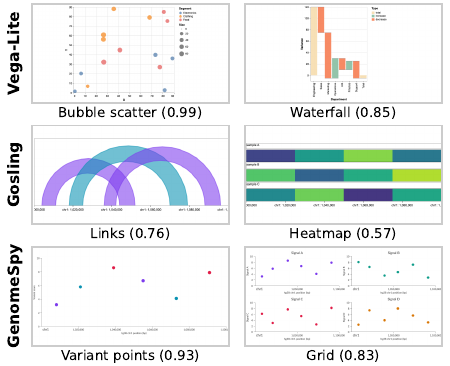}
  \end{minipage}
  \caption{The design space and tasks of our evaluation. Left: one request,
    a stacked bar chart of value by category colored by segment, as Claude
    Opus 5.5 (high) solved it at quality 1.0 with each combination of format
    (JSON or code) and granularity (one whole-spec tool or many constructor
    tools). Right: two of the eight tasks per app, with the mean final
    quality over all runs in parentheses. Six tasks are shared by Gosling and
    GenomeSpy, yet their quality depends on the app: the heatmap reaches
    0.57 in Gosling and 0.82 in GenomeSpy (not shown).}
  \label{fig:interfaces}\label{fig:tasks}
\end{figure*}

\section{Tool Interface Evaluation}
\label{sec:interface}

To find which tool interfaces scale best to large schemas and to inform
\mcpweb's defaults, we asked five questions.
\textbf{Q1}: Does breaking the schema into smaller tools help? \textbf{Q2}: How does the
tool format affect quality or efficiency? \textbf{Q3}: How much schema
documentation is needed? \textbf{Q4}: Which error feedback, if any, helps? \textbf{Q5}:
Does the best interface depend on the model?

To answer these, we explored a design space with two main
dimensions (Figure~\ref{fig:interfaces}). The first is \emph{granularity}: one
tool for the whole spec versus many small \emph{constructor} tools that each expose a
subschema, as \mcpweb's expanded tools do. The second is \emph{format}: JSON tool arguments versus a program that
calls the tools. Each combination ran with \emph{full docs} and
with a compact \emph{schema index} instead, which lists the schema's property
names and types and, for constructors, lets the model look up their
details on demand. Whole-spec interfaces with an index also ran with
\emph{error hints}, which append advice for known failure patterns to the
docs and to matching error messages. A whole spec returned all
errors at once, a constructor program only its first. In total, we compared ten interfaces (Table~\ref{tab:default}).
We tested three apps whose states are visualization
grammar specs with large JSON schemas: Vega-Lite,
Gosling \citep{lyi2022gosling}, and GenomeSpy \citep{lavikka2024genomespy},
with 458, 80, and 297 definitions and 385k, 42k, and 250k tokens.

\textbf{Tasks and models.} For each app, we defined eight tasks
(Figure~\ref{fig:tasks}) that ask for a chart of a given dataset, and ran
each task three times. Vega-Lite served as the development set, and Gosling and GenomeSpy as replication sets.
See live demos at
\href{https://mcp-web.dev/demos}{\nolinkurl{mcp-web.dev/demos}}. We ran every interface with six
model settings: the frontier models GPT-6 Sol and Claude Opus 5.5, each at
high and low reasoning effort, the mid-tier Gemini 3.8 Flash, and the
open-weights DeepSeek V4.1 Flash. We analyzed 4,320 generations, including whole-spec reruns
with fixed docs, plus 963 in follow-ups. To gauge how well models know each app's grammar,
we also asked them for each chart without documentation: their first-try
quality averaged 0.87 on Vega-Lite, 0.61 on Gosling, and 0.23 on GenomeSpy.
All data are available at
\href{https://hf.co/datasets/flekschas/mcp-web-experiments}{\nolinkurl{hf.co/datasets/flekschas/mcp-web-experiments}}.

\begin{table*}[t]
  \centering\footnotesize\setlength{\tabcolsep}{3.2pt}
  \begin{tabular}{@{}llrrrrrrrrrrrr@{}}
    \toprule
    & & \multicolumn{4}{c}{Vega-Lite} & \multicolumn{4}{c}{Gosling}
      & \multicolumn{4}{c}{GenomeSpy} \\
    \cmidrule(lr){3-6}\cmidrule(lr){7-10}\cmidrule(l){11-14}
    Interface & & Quality & Fail & Tokens & Time & Quality & Fail & Tokens & Time
      & Quality & Fail & Tokens & Time \\
    \midrule
    Whole spec, full docs & Code & .974 & 0.0 & 78k & 10 & .755 & 0.7 & 26k & 10 & .863 & 0.7 & 127k & 13 \\
    \rowcolor{defaultrow} & JSON & .976 & 0.0 & 82k & \textbf{8} & .760 & 1.4 & 26k & \textbf{9} & .872 & 0.7 & 136k & \textbf{12} \\
    \addlinespace[2pt]
    Whole spec, index & Code & .965 & 0.0 & 10k & 10 & .749 & 2.8 & \textbf{11k} & 13 & .703 & 12.5 & 23k & 18 \\
     & JSON & .972 & 0.0 & \textbf{9k} & 9 & \textbf{.803} & 0.0 & \textbf{11k} & 13 & .723 & 11.1 & 24k & 20 \\
    \addlinespace[2pt]
    \rowcolor{defaultrow}Whole spec, index, hints & Code & .974 & 0.0 & 10k & 9 & .755 & 2.1 & 14k & 11 & .888 & 0.0 & \textbf{19k} & 14 \\
     & JSON & .967 & 0.7 & 10k & 9 & .732 & 3.5 & 13k & 11 & .860 & 2.1 & \textbf{19k} & 16 \\
    \addlinespace[2pt]
    Constructors, full docs & Code & .959 & 0.0 & 120k & 14 & .615 & 14.6 & 29k & 11 & \textbf{.895} & 0.0 & 148k & 17 \\
     & JSON & .914 & 6.9 & 1.4M & 82 & .723 & 6.3 & 206k & 30 & .888 & 5.6 & 1.2M & 80 \\
    \addlinespace[2pt]
    Constructors, index & Code & \textbf{.979} & 0.0 & 40k & 21 & .637 & 11.8 & 22k & 16 & .868 & 2.8 & 50k & 22 \\
     & JSON & .921 & 6.3 & 227k & 54 & .682 & 6.9 & 119k & 32 & .819 & 11.1 & 447k & 66 \\
    \bottomrule
  \end{tabular}
  \caption{The ten interfaces on each app, over six model settings with
    24 charts each (up to 144 per cell). \emph{Quality} is the mean, \emph{Fail} the
    share (\%) of charts that are invalid or blank (quality 0), and
    \emph{Tokens} and \emph{Time} (s, without rendering) the medians per chart.
    \emph{Index}: a compact schema index
    instead of full docs; \emph{hints}: error hints. Shaded:
    \mcpweb's default and the recommended configuration. Bold marks the
    best quality, tokens, and time per app.}
  \label{tab:default}
\end{table*}

\textbf{Measures.} We scored each final chart's \emph{quality} from 0 to 1.
Half of the score comes from automated task checks and half from an LLM judge
(Claude Opus 5) that rates the rendered chart against a reference render on a
scale from 1 (bad) to 3 (great). Invalid or blank charts score 0. We also recorded tokens,
cost, time, and steps (model calls) per chart. We compared interfaces on paired runs with
task-clustered bootstrap intervals. To validate the judge, a second judge
(GPT-6.1 Sol) rated the first and final charts of all original non-DeepSeek runs
(6,589 ratings) and agreed with the primary judge on 93.7\% (quadratic $\kappa = 0.89$). Both authors also rated a
sample of 180 charts that oversampled rare ratings. Their agreement with the primary judge
(quadratic $\kappa = 0.72$ [0.65, 0.79] and 0.70 [0.62, 0.77]) was lower
than their agreement with each other ($\kappa = 0.90$ [0.85, 0.94]), as the
primary judge was stricter.
However, it was stricter by about the same amount for JSON and code, and
gave a 1 to nearly all charts an author rated 1 (39 of 40 and 37 of 38). Hence, format comparisons
are more reliable than absolute quality levels.

\textbf{Granularity (Q1).} Breaking the schema into constructor tools rarely
paid off. With full docs, constructors called as JSON tools spread their calls over many
turns and needed on average 1.5M tokens and 65\,s per chart, against 82--88k
tokens and 27--33\,s for a whole spec. Calling them
from a program cut tokens 9--19$\times$, cost by 71--85\% (as resent tool definitions were mostly cached),
and time by 58--73\%, and changed quality by $+0.05$ on Vega-Lite, $-0.11$ on Gosling, and $+0.01$
on GenomeSpy ($-0.30$ to $+0.23$ by model). As JSON tools, they took 3--5$\times$ the steps, each
resending all tool definitions. Batching can also help quality: in an exploratory run with
DeepSeek V4.1 Flash on Vega-Lite (24 paired runs), one \texttt{build}
call per attempt raised quality from 0.77 to 0.94 and cut
steps from 17.2 to 3.5, close to code's 0.90 and 2.6 steps. This is in
line with prior work that batches calls through code or a
planner~\citep{kim2024llmcompiler, du2026hypertool} or infers that turns are
the cost~\citep{xu2026devil}. With all errors returned (five settings),
constructors in code cost
1.6--3.6$\times$ as much as a whole spec, lost quality on Gosling ($-0.07$),
and gained little on GenomeSpy ($+0.03$, at most $+0.09$).

\textbf{Format (Q2).} For whole specs with full docs, the format barely mattered: code changed mean quality
by $-0.002$ on Vega-Lite, $-0.005$ on Gosling, and
$-0.009$ on GenomeSpy (all intervals within $\pm 0.05$) and mean tokens by $+$1--10\%. This agrees with recent comparisons on catalogs of many
small tools~\citep{patel2026bitter, rai2026beyondplainmcp} and extends them
to one large recursive schema.

\textbf{Documentation and feedback (Q3, Q4).} The schema index cut tokens
2.4$\times$ on average versus full docs, at similar quality on
Vega-Lite and, for code, on Gosling, where JSON gained 0.04. On GenomeSpy, which models knew least, the index
alone lost quality ($-0.15$ for JSON and $-0.16$ for code). However,
error hints learned from the errors of other tasks won it back ($+0.14$ and
$+0.18$). Such hints are app-specific: on Gosling, they lowered JSON's
quality by 0.07. In a pilot on Vega-Lite with 11 models, returning
all validation errors of a program at once instead of the first raised
the share of charts rated 3 of 3 by 9.8 percentage points and used 2.5$\times$ fewer tokens on average.

\textbf{Models (Q5).} The less a model setting knew an app's schema, the more
the interface mattered: lower first-try quality
went with a larger gap between its best and worst interface
(Spearman's $\rho = -0.81$, $n = 18$). Yet
familiarity and model strength correlated weakly with which format or granularity won
($|\rho| \le 0.27$), but GPT did best with JSON constructors in five of six pairs.

\textbf{Recommendation.} No interface was best on every app
(Table~\ref{tab:default}). However, whole-spec code with an index and error
hints was never far off. It came within 0.048 of each app's best mean
quality and, on average, within 0.043 of each app--model pair's best
(0.17 at worst). Over all charts, it tied for the highest mean quality
(0.872), failed on only 0.7\% of charts, and needed the fewest tokens and
least time at the 95th percentile (57k tokens, 66\,s).

\textbf{Consequences for \mcpweb.}\label{sec:consequences} These results
shaped \mcpweb in three ways. First, as the format barely mattered for whole specs, \mcpweb
uses lightweight JSON tools as the default.
Whole-spec JSON with full docs came within 0.02 of the recommended
code configuration's mean quality on every app (Table~\ref{tab:default})
and needs no sandbox in the client. Second, as constructors rarely beat a
whole spec but cost much more, the code tool by default gives a program one setter for the whole
state.
Third, for large schemas,
\mcpweb offers a schema index for JSON and code alike, and the code
tool returns every error of a program at once, optionally with error hints.

\section{Related Work}
\label{sec:related}

\textbf{Agents that operate apps.}
Early web agents relied on
screenshots~\citep{koh2024visualwebarena, zheng2024seeact} or the
DOM~\citep{zhou2024webarena, deng2023mind2web, huq-etal-2025-cowpilot}.
API-first agents instead call the app's backend directly, which is
faster and more reliable~\citep{lu2025axis, zhang2025apigui}.
ReactGenie~\citep{yang2024reactgenie} lets the GUI and multimodal commands act
on one state model but requires its own state classes and command language. To let agents act through the
frontend itself, the proposed WebMCP standard~\citep{webmcp} lets web pages
register tools with the browser, and VACP~\citep{staehle2026vacp} exposes the
state and interactions of visual analytics apps to agents over MCP. MCP
Apps~\citep{mcpapps} render an app inside an AI chat, where app
tools~\citep{mcpapptools} let the agent operate it, but only inside an MCP host. AG-UI~\citep{agui} streams events between an agent and the
frontend, with separate events for tool calls and state sync, and leaves UI to other specifications. In
these works, parity has to be engineered as an additional layer or requires a
dedicated framework. \mcpweb instead derives the tools from the app's
state schema for any framework and works with any MCP client.

\textbf{Exposing large state and many tools.}
LLM providers reject recursive or very
large schemas in strict mode~\citep{anthropic2026structuredoutputs,
openai2026structuredoutputs, google2026structuredoutput}, and constrained
decoding supports few real-world schemas~\citep{geng2025jsonschemabench}.
Splitting a schema into many tools can overload the context, which retrieval
and deferred loading mitigate~\citep{gan2025ragmcp, fei2025mcpzero,
anthropic2026toolsearch}, while batching calls reduces
turns~\citep{kim2024llmcompiler, du2026hypertool}. Alternatively, agents can write code that calls the
tools~\citep{wang2024codeact, varda2025codemode, jones2025codeexecution}.
Recent studies found that code matches or beats JSON tool
calls~\citep{patel2026bitter} and cuts turns and
tokens~\citep{rai2026beyondplainmcp, xu2026devil,
felendler2026orchestration}, while neither the finest nor the coarsest tool
granularity is best~\citep{paschalides2026granite}. However, all of these
studies use catalogs of small tools with flat schemas, while our evaluation
exposes one large recursive schema of up to 385k
tokens.

\section{Discussion and Conclusion}
\label{sec:conclusion}

Shared declarative state makes human--AI parity possible, even in an existing app as our HiGlass demo~\citep{kerpedjiev2018higlass} shows, but it still depends on the developer exposing the whole state through the GUI and tools. In future work, we want to explore a score for
measuring how much an interface covers the state.

For large state spaces, documentation and error feedback mattered more than
the format, except that code saved turns with many small tools. Hence, a tool interface should be designed
around what it \emph{does} rather than its syntax. Since the best interface varied by case, \mcpweb allows switching effortlessly between JSON and code.

The main limitation of our study is that models may have seen the three
grammars in training, while an app's own schema is new to
them. Hence, our results may not fully transfer. GenomeSpy,
on which models scored lowest without documentation, is our closest proxy,
and there the choice of interface mattered most (Q5). Fixing known Gosling scoring
bugs would add 0.02--0.07 quality but keep the best interface. Testing \mcpweb on a
private, large schema remains for future work.

In conclusion, \mcpweb shows that once a web app's state is declarative and well described, human--AI parity takes little more than exposing that state as tools, even for large state spaces.

\section*{Acknowledgments}

\mcpweb's architecture and design are the first author's, refined with Claude (Anthropic). Claude Code wrote most code (libraries, demos, evaluation, analysis). The story and arguments are the authors'. Claude checked structure, completeness, and numbers and drafted and reworded text.

\bibliography{refs}

\begin{thebibliography}{37}
\providecommand{\natexlab}[1]{#1}

\bibitem[{{Anthropic}(2026{\natexlab{a}})}]{mcpapptools}
{Anthropic}. 2026{\natexlab{a}}.
\newblock App tools.
\newblock \url{https://claude.com/docs/connectors/building/mcp-apps/app-tools}.
\newblock Claude connector documentation for MCP Apps. Accessed 2026-11-26.

\bibitem[{{Anthropic}(2026{\natexlab{b}})}]{anthropic2026structuredoutputs}
{Anthropic}. 2026{\natexlab{b}}.
\newblock Structured outputs.
\newblock
  \url{https://platform.claude.com/docs/en/build-with-claude/structured-outputs}.
\newblock Claude API documentation. Accessed 2026-11-26.

\bibitem[{{Anthropic}(2026{\natexlab{c}})}]{anthropic2026toolsearch}
{Anthropic}. 2026{\natexlab{c}}.
\newblock Tool search tool.
\newblock
  \url{https://platform.claude.com/docs/en/agents-and-tools/tool-use/tool-search-tool}.
\newblock Claude API documentation. Accessed 2026-11-26.

\bibitem[{{CopilotKit}(2025)}]{agui}
{CopilotKit}. 2025.
\newblock {AG-UI}: The agent-user interaction protocol.
\newblock \url{https://docs.ag-ui.com}.

\bibitem[{Deng et~al.(2023)Deng, Gu, Zheng, Chen, Stevens, Wang, Sun, and
  Su}]{deng2023mind2web}
Xiang Deng, Yu~Gu, Boyuan Zheng, Shijie Chen, Samuel Stevens, Boshi Wang, Huan
  Sun, and Yu~Su. 2023.
\newblock {Mind2Web}: Towards a generalist agent for the web.
\newblock In \emph{Advances in Neural Information Processing Systems
  (NeurIPS)}.

\bibitem[{Du et~al.(2026)Du, Zhou, Ge, Wang, Pang, Tang, Zheng, Dai, Yang, and
  Chen}]{du2026hypertool}
Yaxin Du, Yifan Zhou, Yujie Ge, Jiajun Wang, Xianghe Pang, Shuo Tang, Tuney
  Zheng, Bryan Dai, Jian Yang, and Siheng Chen. 2026.
\newblock \href {https://arxiv.org/abs/2606.13663} {{HyperTool}: Beyond
  step-wise tool calls for tool-augmented agents}.
\newblock \emph{Preprint}, arXiv:2606.13663.

\bibitem[{Fei et~al.(2025)Fei, Zheng, and Feng}]{fei2025mcpzero}
Xiang Fei, Xiawu Zheng, and Hao Feng. 2025.
\newblock \href {https://arxiv.org/abs/2506.01056} {{MCP-Zero}: Active tool
  discovery for autonomous {LLM} agents}.
\newblock \emph{Preprint}, arXiv:2506.01056.

\bibitem[{Felendler et~al.(2026)Felendler, Gandhi, Habler, Elovici, and
  Shabtai}]{felendler2026orchestration}
Yuval Felendler, Parth~A. Gandhi, Idan Habler, Yuval Elovici, and Asaf Shabtai.
  2026.
\newblock \href {https://arxiv.org/abs/2602.15945} {From tool orchestration to
  code execution: A study of {MCP} design choices}.
\newblock \emph{Preprint}, arXiv:2602.15945.

\bibitem[{Gan and Sun(2025)}]{gan2025ragmcp}
Tiantian Gan and Qiyao Sun. 2025.
\newblock \href {https://arxiv.org/abs/2505.03275} {{RAG-MCP}: Mitigating
  prompt bloat in {LLM} tool selection via retrieval-augmented generation}.
\newblock \emph{Preprint}, arXiv:2505.03275.

\bibitem[{Geng et~al.(2025)Geng, Cooper, Moskal, Jenkins, Berman, Ranchin,
  West, Horvitz, and Nori}]{geng2025jsonschemabench}
Saibo Geng, Hudson Cooper, Micha{\l} Moskal, Samuel Jenkins, Julian Berman,
  Nathan Ranchin, Robert West, Eric Horvitz, and Harsha Nori. 2025.
\newblock \href {https://arxiv.org/abs/2501.10868} {{JSONSchemaBench}: A
  rigorous benchmark of structured outputs for language models}.
\newblock \emph{Preprint}, arXiv:2501.10868.

\bibitem[{{Google}(2026)}]{google2026structuredoutput}
{Google}. 2026.
\newblock Structured output.
\newblock \url{https://ai.google.dev/gemini-api/docs/structured-output}.
\newblock Gemini API documentation (redirects to
  aistudio.google.com/docs/structured-output). Accessed 2026-11-26.

\bibitem[{Horvitz(1999)}]{horvitz1999mixed}
Eric Horvitz. 1999.
\newblock Principles of mixed-initiative user interfaces.
\newblock In \emph{Proceedings of the SIGCHI Conference on Human Factors in
  Computing Systems (CHI)}, pages 159--166.

\bibitem[{Hsieh et~al.(2023)Hsieh, Chen, Li, Fujii, Ratner, Lee, Krishna, and
  Pfister}]{hsieh2023tooldoc}
Cheng-Yu Hsieh, Si-An Chen, Chun-Liang Li, Yasuhisa Fujii, Alexander Ratner,
  Chen-Yu Lee, Ranjay Krishna, and Tomas Pfister. 2023.
\newblock \href {https://arxiv.org/abs/2308.00675} {Tool documentation enables
  zero-shot tool-usage with large language models}.
\newblock \emph{Preprint}, arXiv:2308.00675.

\bibitem[{Huq et~al.(2025)Huq, Wang, Xu, Ou, Zhou, Bigham, and
  Neubig}]{huq-etal-2025-cowpilot}
Faria Huq, Zora~Zhiruo Wang, Frank~F. Xu, Tianyue Ou, Shuyan Zhou, Jeffrey~P.
  Bigham, and Graham Neubig. 2025.
\newblock \href {https://doi.org/10.18653/v1/2025.naacl-demo.17} {{C}ow{P}ilot:
  A framework for autonomous and human-agent collaborative web navigation}.
\newblock In \emph{Proceedings of the 2025 Conference of the Nations of the
  Americas Chapter of the Association for Computational Linguistics: Human
  Language Technologies (System Demonstrations)}, pages 163--172.

\bibitem[{Jones and Kelly(2025)}]{jones2025codeexecution}
Adam Jones and Conor Kelly. 2025.
\newblock Code execution with {MCP}: Building more efficient agents.
\newblock Anthropic Engineering,
  \url{https://www.anthropic.com/engineering/code-execution-with-mcp}.
\newblock November 4, 2025.

\bibitem[{Kerpedjiev et~al.(2018)Kerpedjiev, Abdennur, Lekschas, McCallum,
  Dinkla, Strobelt, Luber, Ouellette, Azhir, Kumar
  et~al.}]{kerpedjiev2018higlass}
Peter Kerpedjiev, Nezar Abdennur, Fritz Lekschas, Chuck McCallum, Kasper
  Dinkla, Hendrik Strobelt, Jacob~M Luber, Scott~B Ouellette, Alaleh Azhir,
  Nikhil Kumar, et~al. 2018.
\newblock {HiGlass}: web-based visual exploration and analysis of genome
  interaction maps.
\newblock \emph{Genome Biology}, 19(1):125.

\bibitem[{Kim et~al.(2024)Kim, Moon, Tabrizi, Lee, Mahoney, Keutzer, and
  Gholami}]{kim2024llmcompiler}
Sehoon Kim, Suhong Moon, Ryan Tabrizi, Nicholas Lee, Michael~W. Mahoney, Kurt
  Keutzer, and Amir Gholami. 2024.
\newblock An {LLM} compiler for parallel function calling.
\newblock In \emph{Proceedings of the 41st International Conference on Machine
  Learning}, volume 235 of \emph{Proceedings of Machine Learning Research},
  pages 24370--24391. PMLR.

\bibitem[{Koh et~al.(2024)Koh, Lo, Jang, Duvvur, Lim, Huang, Neubig, Zhou,
  Salakhutdinov, and Fried}]{koh2024visualwebarena}
Jing~Yu Koh, Robert Lo, Lawrence Jang, Vikram Duvvur, Ming~Chong Lim, Po-Yu
  Huang, Graham Neubig, Shuyan Zhou, Ruslan Salakhutdinov, and Daniel Fried.
  2024.
\newblock \href {https://doi.org/10.18653/v1/2024.acl-long.50}
  {{VisualWebArena}: Evaluating multimodal agents on realistic visual web
  tasks}.
\newblock In \emph{Proceedings of the 62nd Annual Meeting of the Association
  for Computational Linguistics (Volume 1: Long Papers)}, pages 881--905.

\bibitem[{Lavikka et~al.(2024)Lavikka, Oikkonen, Li, Muranen, Micoli, Marchi,
  Lahtinen, Huhtinen, Lehtonen, Hietanen, Hynninen, Virtanen, and
  Hautaniemi}]{lavikka2024genomespy}
Kari Lavikka, Jaana Oikkonen, Yilin Li, Taru Muranen, Giulia Micoli, Giovanni
  Marchi, Alexandra Lahtinen, Kaisa Huhtinen, Rainer Lehtonen, Sakari Hietanen,
  Johanna Hynninen, Anni Virtanen, and Sampsa Hautaniemi. 2024.
\newblock \href {https://doi.org/10.1093/gigascience/giae040} {Deciphering
  cancer genomes with {GenomeSpy}: a grammar-based visualization toolkit}.
\newblock \emph{GigaScience}, 13:giae040.

\bibitem[{Lu et~al.(2025)Lu, Zhang, Yang, Zhang, Wang, Du, Lin, Rajmohan,
  Zhang, and Zhang}]{lu2025axis}
Junting Lu, Zhiyang Zhang, Fangkai Yang, Jue Zhang, Lu~Wang, Chao Du, Qingwei
  Lin, Saravan Rajmohan, Dongmei Zhang, and Qi~Zhang. 2025.
\newblock \href {https://doi.org/10.18653/v1/2025.acl-long.381} {{AXIS}:
  Efficient human-agent-computer interaction with {API}-first {LLM}-based
  agents}.
\newblock In \emph{Proceedings of the 63rd Annual Meeting of the Association
  for Computational Linguistics (Volume 1: Long Papers)}, pages 7711--7743,
  Vienna, Austria. Association for Computational Linguistics.

\bibitem[{L'Yi et~al.(2022)L'Yi, Wang, Lekschas, and
  Gehlenborg}]{lyi2022gosling}
Sehi L'Yi, Qianwen Wang, Fritz Lekschas, and Nils Gehlenborg. 2022.
\newblock Gosling: A grammar-based toolkit for scalable and interactive
  genomics data visualization.
\newblock \emph{IEEE Transactions on Visualization and Computer Graphics},
  28(1):140--150.

\bibitem[{{Model Context Protocol}(2025)}]{mcpapps}
{Model Context Protocol}. 2025.
\newblock {MCP Apps}: Extending servers with interactive user interfaces.
\newblock
  \url{https://blog.modelcontextprotocol.io/posts/2025-11-21-mcp-apps/}.
\newblock Model Context Protocol Blog, November 21, 2025.

\bibitem[{{OpenAI}(2026)}]{openai2026structuredoutputs}
{OpenAI}. 2026.
\newblock Structured model outputs.
\newblock
  \url{https://developers.openai.com/api/docs/guides/structured-outputs}.
\newblock OpenAI API documentation. Accessed 2026-11-26.

\bibitem[{Paschalides et~al.(2026)Paschalides, Symeonides, Pallis, and
  Dikaiakos}]{paschalides2026granite}
Demetris Paschalides, Moysis Symeonides, George Pallis, and Marios~D.
  Dikaiakos. 2026.
\newblock {MCP-GRANITE} benchmark: {GRAN}ularity interface {TE}sting for
  {MCP}-based {LLM} agents.
\newblock In \emph{Proceedings of the 34th International Symposium on the
  Modeling, Analysis, and Simulation of Computer and Telecommunication Systems
  (MASCOTS)}.
\newblock ArXiv:2609.24161.

\bibitem[{Patel et~al.(2026)Patel, Sen, Lumer, and Subbiah}]{patel2026bitter}
Ishan Patel, Sahil Sen, Elias Lumer, and Vamse~Kumar Subbiah. 2026.
\newblock \href {https://arxiv.org/abs/2608.06370} {The bitter lesson of tool
  calling}.
\newblock \emph{Preprint}, arXiv:2608.06370.

\bibitem[{Rai(2026)}]{rai2026beyondplainmcp}
Abhishek Rai. 2026.
\newblock \href {https://arxiv.org/abs/2611.19123} {Beyond plain {MCP}: Do
  decision models and code mode make tool use cheaper and faster?}
\newblock \emph{Preprint}, arXiv:2611.19123.

\bibitem[{Satyanarayan et~al.(2017)Satyanarayan, Moritz, Wongsuphasawat, and
  Heer}]{satyanarayan2017vegalite}
Arvind Satyanarayan, Dominik Moritz, Kanit Wongsuphasawat, and Jeffrey Heer.
  2017.
\newblock {Vega-Lite}: A grammar of interactive graphics.
\newblock \emph{IEEE Transactions on Visualization and Computer Graphics},
  23(1):341--350.

\bibitem[{St{\"a}hle et~al.(2026)St{\"a}hle, Gyarmati, Spinner, Sevastjanova,
  Moritz, and El-Assady}]{staehle2026vacp}
Tobias St{\"a}hle, P{\'e}ter~Ferenc Gyarmati, Thilo Spinner, Rita Sevastjanova,
  Dominik Moritz, and Mennatallah El-Assady. 2026.
\newblock \href {https://doi.org/10.48550/arXiv.2603.29322} {{VACP}: {Visual
  Analytics Context Protocol}}.
\newblock \emph{Preprint}, arXiv:2603.29322.
\newblock Presented at IEEE VIS 2026.

\bibitem[{Varda and Pai(2025)}]{varda2025codemode}
Kenton Varda and Sunil Pai. 2025.
\newblock Code mode: the better way to use {MCP}.
\newblock Cloudflare Blog, \url{https://blog.cloudflare.com/code-mode/}.
\newblock September 26, 2025.

\bibitem[{{W3C Web Machine Learning Community Group}(2026)}]{webmcp}
{W3C Web Machine Learning Community Group}. 2026.
\newblock {WebMCP}.
\newblock \url{https://webmachinelearning.github.io/webmcp/}.
\newblock W3C Community Group Draft.

\bibitem[{Wang et~al.(2024)Wang, Chen, Yuan, Zhang, Li, Peng, and
  Ji}]{wang2024codeact}
Xingyao Wang, Yangyi Chen, Lifan Yuan, Yizhe Zhang, Yunzhu Li, Hao Peng, and
  Heng Ji. 2024.
\newblock Executable code actions elicit better {LLM} agents.
\newblock In \emph{Proceedings of the 41st International Conference on Machine
  Learning (ICML)}.

\bibitem[{Xu et~al.(2026)Xu, Saghir, Wu, C{\^o}t{\'e}, Wang, Lakkaraju, Pei,
  and Zhang}]{xu2026devil}
Xiangzhe Xu, Hamidreza Saghir, Qianhui Wu, Marc-Alexandre C{\^o}t{\'e}, Tong
  Wang, Kiran Lakkaraju, Kexin Pei, and Xiangyu Zhang. 2026.
\newblock The devil is in the interface: Evaluating how tool architecture
  shapes coding agent behavior.
\newblock In \emph{Conference on Language Modeling (COLM)}.
\newblock ArXiv:2608.11386.

\bibitem[{Xu and Wu(2026)}]{xu2026mcperrors}
Xiaonan Xu and Wenjing Wu. 2026.
\newblock \href {https://arxiv.org/abs/2609.35381} {{MCP} error messages
  written for developers hurt the most capable agents most}.
\newblock \emph{Preprint}, arXiv:2609.35381.

\bibitem[{Yang et~al.(2024)Yang, Shi, Zhang, Li, Rosli, Jain, Zhang, Li,
  Landay, and Lam}]{yang2024reactgenie}
Jackie~Junrui Yang, Yingtian Shi, Yuhan Zhang, Karina Li, Daniel~Wan Rosli,
  Anisha Jain, Shuning Zhang, Tianshi Li, James~A. Landay, and Monica~S. Lam.
  2024.
\newblock \href {https://doi.org/10.1145/3613904.3642517} {{ReactGenie}: A
  development framework for complex multimodal interactions using large
  language models}.
\newblock In \emph{Proceedings of the CHI Conference on Human Factors in
  Computing Systems}, pages 1--23.

\bibitem[{Zhang et~al.(2025)Zhang, He, Li, Qin, Kang, Lin, Rajmohan, and
  Zhang}]{zhang2025apigui}
Chaoyun Zhang, Shilin He, Liqun Li, Si~Qin, Yu~Kang, Qingwei Lin, Saravan
  Rajmohan, and Dongmei Zhang. 2025.
\newblock \href {https://arxiv.org/abs/2503.11069} {{API} agents vs. {GUI}
  agents: Divergence and convergence}.
\newblock \emph{Preprint}, arXiv:2503.11069.
\newblock Venue unresolved: ICML 2025 main track or Computer Use Agents
  workshop.

\bibitem[{Zheng et~al.(2024)Zheng, Gou, Kil, Sun, and Su}]{zheng2024seeact}
Boyuan Zheng, Boyu Gou, Jihyung Kil, Huan Sun, and Yu~Su. 2024.
\newblock {GPT-4V(ision)} is a generalist web agent, if grounded.
\newblock In \emph{Proceedings of the 41st International Conference on Machine
  Learning}, volume 235 of \emph{PMLR}, pages 61349--61385.

\bibitem[{Zhou et~al.(2024)Zhou, Xu, Zhu, Zhou, Lo, Sridhar, Cheng, Ou, Bisk,
  Fried, Alon, and Neubig}]{zhou2024webarena}
Shuyan Zhou, Frank~F Xu, Hao Zhu, Xuhui Zhou, Robert Lo, Abishek Sridhar,
  Xianyi Cheng, Tianyue Ou, Yonatan Bisk, Daniel Fried, Uri Alon, and Graham
  Neubig. 2024.
\newblock {WebArena}: A realistic web environment for building autonomous
  agents.
\newblock In \emph{International Conference on Learning Representations
  (ICLR)}.

\end{thebibliography}

\appendix

\end{document}